\documentclass[conference,10pt,letterpaper]{IEEEtran}
\IEEEoverridecommandlockouts

\usepackage[T1]{fontenc}
\usepackage{amsmath,amssymb,amsthm}
\usepackage{cite}
\usepackage{graphicx}
\usepackage{microtype}
\usepackage{booktabs}
\usepackage{enumitem}
\usepackage{xurl}
\PassOptionsToPackage{hyphens}{url}
\usepackage[hidelinks]{hyperref}

\newtheorem{finding}{Finding}

\title{Measuring the Network Cost of\\
Post-Quantum Signatures in Bitcoin Core%
\thanks{This work has been submitted to the IEEE for possible publication.
Copyright may be transferred without notice, after which this version may no~longer~be~accessible.}}

\author{
\IEEEauthorblockN{Vincent Cautaerts\textsuperscript{1,2},
Kevin Bogner\textsuperscript{1},
Varesh Mishra\textsuperscript{1},
Tom Van Cutsem\textsuperscript{2,3},
and Bart Preneel\textsuperscript{1}}
\IEEEauthorblockA{\textsuperscript{1}COSIC, KU Leuven, Belgium \quad
\textsuperscript{2}DistriNet, KU Leuven, Belgium \quad
\textsuperscript{3}Nokia Bell Labs, Belgium}
}
\hypersetup{
    pdftitle={Measuring the Network Cost of Post-Quantum Signatures in Bitcoin Core},
    pdfauthor={Vincent Cautaerts, Kevin Bogner, Varesh Mishra, Tom Van Cutsem, Bart Preneel}
}

\begin{document}
\maketitle

\begin{abstract}
Post-quantum public keys and signatures are many times larger than those of ECDSA, yet, to our knowledge, their effect on Bitcoin's network has not been measured with Bitcoin Core on a geographically distributed network.
We integrate HAWK-512, a lattice-based signature scheme, into Bitcoin Core as a new witness output type, and validate it on a regtest network.
We compare HAWK-512 with ECDSA on a private 1000-node Bitcoin network deployed across 26 AWS regions, with an empirically motivated topology and a 30-block test run per scheme.
Full HAWK-512 blocks hold 0.275 times as many transactions as full ECDSA blocks and are 2.10 times as large, as Bitcoin's weight accounting predicts, which lowers capacity at the ten-minute block target from 11.9 to 3.3 transactions per second.
The per-transaction connection time was similar for both schemes (0.88 times), so block connection time scales with the number of transactions per block.
The ECDSA transaction injection rate was too low to keep its blocks full, so block propagation could not be compared at equal fill, and with few blocks per scheme it is not possible to determine whether HAWK-512 blocks propagate more slowly. Block capacity is the largest cost we measured in this testbed.
HAWK was withdrawn from NIST's standardisation process in July 2026 after a key-recovery attack, so we report it as a measured case rather than a recommendation.
\end{abstract}

\section{Introduction}\label{sec:intro}
Shor's algorithm~\cite{shor1997polynomial} allows a cryptographically relevant quantum computer (CRQC) to solve the discrete logarithm problem in polynomial time, which breaks the Elliptic Curve Digital Signature Algorithm (ECDSA) and the Schnorr signatures that secure Bitcoin.
Recent estimates have sharply reduced the quantum resources needed for such an attack~\cite{babbush2026securingellipticcurvecryptocurrencies}.
Mosca's argument that a system is already at risk once its migration time plus the required security lifetime exceeds the time to a CRQC~\cite{mosca2018cybersecurity} applies directly to Bitcoin, whose migration needs coordination across the whole ecosystem.
Post-quantum signature schemes that resist such attacks already exist.
NIST has standardised ML-DSA~\cite{nist2024fips204} and SLH-DSA~\cite{nist2024fips205} and selected Falcon for standardisation as FN-DSA~\cite{nist2022ir8413}.

For Bitcoin, however, the impact of switching to such schemes is hard to estimate.
Their public keys and signatures together occupy about 15 to 160 times the space of ECDSA's, which directly reduces how many transactions fit in a block.
Their effect on block validation and propagation is less direct, because it also depends on how Bitcoin Core relays and validates transactions and blocks.
Prior work has estimated these costs analytically or in small-scale simulations~\cite{leonchavez2022postquantum,kim2024postquantum} and measured post-quantum overheads on other blockchain platforms~\cite{holcomb2021pqfabric,allende2023quantum}.
To our knowledge, none has measured the impact with Bitcoin Core on a geographically distributed network.

This paper addresses this gap.
We integrate the lattice-based scheme HAWK-512~\cite{hawk2024spec} into Bitcoin Core as a new witness output type, \emph{P2QPKH} (Pay-to-Quantum-Public-Key-Hash), which coexists with the existing output types.
We then compare it with ECDSA on a globally distributed private Bitcoin network of 1000 nodes, deployed on AWS with an empirically motivated topology.
All measurements are taken on a fresh chain from genesis; migration of the live network is outside the scope of this paper.

When we designed the experiments, HAWK-512 was a second-round candidate in NIST's additional-signature process~\cite{nist2024ir8528}.
HAWK advanced to the third round in May 2026~\cite{nist2026ir8610}.
In July 2026, Straznickas and Weis showed that HAWK-\(n\) key recovery reduces to an exact shortest-vector problem in dimension \(n/2+1\), which lowers the estimated key-recovery cost of HAWK-512 from \(2^{150}\) to at most \(2^{108}\) gates~\cite{straznickas2026hawk}.
The HAWK team withdrew the scheme shortly afterwards~\cite{hawk2024website,nist2026round3}.
We therefore treat HAWK-512 as a historical measured case and do not recommend it for deployment.
Our capacity model depends on a scheme only through its key and signature sizes, but our connection-time and propagation measurements characterise only the HAWK-512 implementation we tested.

\paragraph*{Contributions}
\begin{itemize}[nosep]
    \item A post-quantum extension of Bitcoin Core that introduces the P2QPKH witness output.
    \item A benchmarking methodology and reusable platform that deploys 1000 Bitcoin Core nodes across 26 AWS regions, with an empirically motivated topology and a Poisson mining model.
    \item An empirical evaluation of HAWK-512's network-level impact on block capacity, block connection time, throughput and block propagation, together with a capacity model for comparing other schemes.
    \item An analysis of what the propagation data can and cannot show.
\end{itemize}

\section{Background}\label{sec:prelim}

\subsection{Bitcoin Signatures and Output Types}
Bitcoin~\cite{nakamoto2009bitcoin} secures ownership of its Unspent Transaction Outputs (UTXOs) with ECDSA~\cite{johnson2001ecdsa} on the curve secp256k1 for all output types except Taproot, which relies on Schnorr signatures~\cite{wuille2020bip340}.
Both rely on the hardness of the Elliptic Curve Discrete Logarithm Problem and target 128-bit security, so we compare the smallest parameter set of each post-quantum scheme.
Spending a UTXO requires satisfying its \emph{ScriptPubKey} (locking script) with data supplied in the \emph{ScriptSig} or, since Segregated Witness (SegWit), in a separate \emph{witness} field.
SegWit introduced a weight-unit (wu) accounting system that charges non-witness bytes four times and witness bytes once, capping blocks at \(U_{\mathrm{max}}=4{,}000{,}000\)~wu~\cite{lombrozo2015bip141}.
Pay-to-Witness-Public-Key-Hash (P2WPKH) outputs move the key and signature into the witness and are recognised by the ScriptPubKey \texttt{OP\_0 <20-byte key hash>}, while Taproot (P2TR) outputs use \texttt{OP\_1 <32-byte tweaked key>}.
Bitcoin Core assigns no consensus rules to witness versions 2 to 16.
Unmodified nodes treat such outputs as anyone-can-spend under consensus~\cite{lombrozo2015bip141} and by default do not relay transactions that spend them~\cite{beast2024bip360}.

\subsection{Quantum Vulnerabilities in Bitcoin}\label{sec:threat}
Grover's algorithm~\cite{grover1996fastquantummechanicalalgorithm} gives only a quadratic speedup against hash preimage search and is not considered a credible threat to Bitcoin's hash functions and its mining mechanism~\cite{rodenburg2017blockchain,babbush2026securingellipticcurvecryptocurrencies}.
The severe threat is to digital signatures since Shor's algorithm derives the ECDSA or Schnorr private key from a public key in polynomial time~\cite{proos2004shorsdiscretelogarithmquantum,IKEDA2018199}.
Most outputs hide the public key behind a hash until spent, so an attacker must break the key while the spending transaction is unconfirmed (a \emph{short-exposure} or on-spend attack).
Outputs whose public key is permanently visible, such as pay-to-public-key (P2PK) and P2TR outputs and reused addresses, are exposed indefinitely (\emph{long-exposure} attacks)~\cite{owens2024bitcoin,beast2024bip360}.
Babbush et al.\ estimate that a superconducting machine with fewer than half a million physical qubits could derive a key 9 to 12 minutes after it is revealed~\cite{babbush2026securingellipticcurvecryptocurrencies}.
With a derivation time of about 9 minutes, an on-spend attack on a Bitcoin transaction would succeed with probability just below 41\% under idealised assumptions.
They also estimate that about 6.9M BTC sit in outputs whose public keys are already exposed.
While current quantum hardware remains far from that scale~\cite{quantinuum2025helios,ibm2024quantumroadmap}, Bitcoin should still prepare for this threat.

\section{Related Work}\label{sec:related}
Stewart et al.~\cite{stewart2018committing} identify public-key unveiling and transaction hijacking as Bitcoin's main quantum threats and propose a commit-delay-reveal soft fork for migrating funds.
BIP~360~\cite{beast2024bip360} proposes Pay-to-Merkle-Root (P2MR), a witness version 2 output that commits only to a script-tree root and removes Taproot's quantum-vulnerable key-path spend, leaving post-quantum signatures to a future proposal.
León-Chávez et al.~\cite{leonchavez2022postquantum} analyse NIST round-3 signature candidates against Bitcoin's requirements and find that even Falcon and Dilithium substantially reduce block capacity.
Fernández-Caramés and Fraga-Lamas~\cite{fernandez2020postquantum} review five post-quantum families for blockchain use and identify lattice-based schemes as among the most promising.
Hash-based proposals include XNYSS, a stateful scheme that exploits blockchain structure~\cite{vanderlinde2018postquantum}, reduced-signature-count SPHINCS+ variants~\cite{cryptoeprint:2022/1725,kudinov2025hashbased}, and the Quantum Resistant Ledger, a new chain rather than a Bitcoin retrofit~\cite{waterland2018qrl}.
Semmouni et al.~\cite{semmouni2019bitcoin} propose replacing ECDSA with the lattice-based TESLA\#, though only theoretically.
A separate line of work explores quantum-hardware-based security, which requires quantum devices on the user side~\cite{ikeda2017qbitcoin,jogenfors2016quantumbitcoin,kiktenko2017quantumsecured}.

Measured post-quantum overheads exist for other platforms.
PQFabric adds hybrid classical and post-quantum signatures to Hyperledger Fabric~\cite{holcomb2021pqfabric}, and Allende et al.\ retrofit Falcon signatures into an existing Ethereum-based network~\cite{allende2023quantum}.
Kim et al.~\cite{kim2024postquantum} integrate Falcon into a delegated proof-of-luck consensus and evaluate it in a fully meshed NS3 simulation, where Falcon-512 reaches about a quarter of the throughput of its elliptic-curve baseline.
On the networking side, Decker and Wattenhofer~\cite{decker2013information} measured block propagation in the live Bitcoin network before compact blocks were introduced.
Croman et al.~\cite{croman2016scaling} and Gervais et al.~\cite{gervais2016security} relate block size and propagation delay to throughput, stale blocks and security, and NC-Max~\cite{zhang2023ncmax} attributes propagation latency under compact-block relay~\cite{corallo2016bip152} to transactions that have not yet propagated when a block arrives.
Our work differs by measuring Bitcoin Core itself, extended with a post-quantum output type, on a physically deployed and geographically distributed network.

\section{Signature Schemes and Capacity Model}\label{sec:selection}

\subsection{Candidates}\label{sec:qualcomp}
Size is the bottleneck for Bitcoin, since public keys and signatures are stored on-chain per spent UTXO and directly bound block capacity.
Verification speed matters because every node verifies every transaction.
Table~\ref{tab:sigsize} compares ECDSA with ML-DSA (FIPS~204~\cite{nist2024fips204}, Module-LWE/Module-SIS~\cite{cryptoeprint:2012/090}), SLH-DSA / SPHINCS+ (FIPS~205~\cite{nist2024fips205}, hash-based), Falcon (NTRU lattices~\cite{fouque2020falcon}) and HAWK~\cite{hawk2024spec}.
ML-DSA verifies fastest but produces the largest key/signature combination among the lattice-based candidates.
SPHINCS+ rests entirely on hash-function hardness, the most conservative assumption of the four, at the cost of large signatures.
Falcon achieves compact keys and signatures, but its FFT-based signing uses floating-point arithmetic, which complicates constant-time implementation~\cite{fouque2020falcon}; its verification uses integer arithmetic, so this affects signers rather than validating nodes.
HAWK matched Falcon's size and verification time without floating-point arithmetic, but its security rested on the one-more shortest vector problem and the search module lattice isomorphism problem, which NIST considered less studied than the assumptions behind Falcon~\cite{nist2024ir8528}.
We selected HAWK-512 as the implementation target on these grounds, before the attack described in Section~\ref{sec:intro}.
Reduced-signature-count SPHINCS+ parameter sets shrink signatures substantially~\cite{cryptoeprint:2022/1725,kudinov2025hashbased}, but their security depends on bounding the number of signatures per key, which Bitcoin does not enforce, so we omit our measurements of them.

\begin{table}[t]
\centering
\caption{Key and signature sizes, isolated verification time and predicted capacity per scheme.}\label{tab:sigsize}
\small
\setlength{\tabcolsep}{4pt}
\begin{tabular}{@{}lrrrrrr@{}}
\toprule
Scheme & PK & Sig & \(\alpha\) & Verif. & \(r_n\) & \(r_B\) \\ \midrule
ECDSA         & 33   & 72    & 1.00  & 1.00  & 1.000 & 1.00 \\
ML-DSA-44     & 1312 & 2420  & 35.5  & 0.25  & 0.140 & 2.38 \\
Falcon-512    & 897  & 657   & 14.8  & 0.97  & 0.289 & 2.14 \\
HAWK-512      & 1024 & 555   & 15.0  & 1.00  & 0.286 & 2.15 \\
SPHINCS+-128s & 32   & 7856  & 75.1  & 4.90  & 0.070 & 2.49 \\
SPHINCS+-128f & 32   & 17088 & 163.0 & 14.71 & 0.033 & 2.55 \\
\bottomrule
\end{tabular}\par
\vspace{4pt}
\parbox{\columnwidth}{\footnotesize Sizes in bytes; \(\alpha=c_{\mathrm{scheme}}/c_{\mathrm{ecdsa}}\), where \(c\) is the combined public-key and signature size. Verification time is relative to ECDSA in an isolated benchmark on an Intel i7-1165G7 (mean cycle count over 10 verifications per post-quantum scheme and 50 for the baseline; liboqs for ML-DSA, Falcon and SPHINCS+ SHAKE variants, reference code for HAWK, OpenSSL ECDSA on P-256 as baseline).\ \(r_n\) and \(r_B\) are model predictions of the maximum transactions per block and the full-block size relative to ECDSA for a one-input, two-output transaction (Section~\ref{sec:alg-benchmark}).}
\end{table}

\subsection{Capacity Model}\label{sec:alg-benchmark}
We model the effect of signature size on block capacity for a reference transaction with one input (P2WPKH or P2QPKH), unlocked with a public key and a signature, and two outputs guarded by a HASH160, matching the workload of Section~\ref{sec:workload}.
Let \(c\) be the scheme's combined public-key and signature size, \(t\) the size of the remaining transaction bytes (\(t=121\)), \(w=4\) the witness weight ratio and \(b=80\) the size of the block's fixed part.
Approximating the transaction weight as \(W = wt+c\) and dividing by \(c_{\mathrm{ecdsa}}\) gives the transaction-weight ratio
\begin{equation}
r_W(\alpha) = \frac{W_{\mathrm{scheme}}}{W_{\mathrm{ecdsa}}} = \frac{w\beta+\alpha}{w\beta+1}, \qquad \beta = \frac{t}{c_{\mathrm{ecdsa}}}.
\end{equation}
Since the maximum number of transactions per block, \(n_{\mathrm{max}}=(U_{\mathrm{max}}-wb)/W\), scales inversely with transaction weight, \(r_n = n_{\mathrm{max},\mathrm{scheme}}/n_{\mathrm{max},\mathrm{ecdsa}} = 1/r_W\).
Similarly, the block size at \(n=n_{\mathrm{max}}\) is \(B = b + (U_{\mathrm{max}}-wb)(t+c)/(wt+c)\), and \(r_B = B_{\mathrm{scheme}}/B_{\mathrm{ecdsa}}\).
For HAWK-512 (\(\alpha=15.038\)), the model predicts \(r_n=0.286\) and \(r_B=2.15\).
Even the most compact post-quantum secure candidates therefore reduce the maximum number of transactions per block about 3.5-fold.
The model assigns full weight to all non-cryptographic bytes, resulting in 589~wu for the ECDSA reference transaction compared to 561~wu for the benchmark P2WPKH transaction. Consequently, the model predicts 6791 ECDSA transactions per full block, rather than 7116. The model also omits the 8000~wu that Bitcoin Core reserves by default for the coinbase.
With the exact weights of the benchmark transactions, 561~wu for P2WPKH and 2041~wu for P2QPKH, a block template of 3{,}992{,}000~wu holds 7115 ECDSA or 1955 HAWK-512 transactions besides the coinbase, which matches the fullest benchmark blocks.
The closed form therefore serves to compare schemes, with an error of a few percent.
Falcon-512's predicted capacity lies within about 1\% of HAWK-512's, but this is a theoretical model prediction, not a measurement.

\section{HAWK-512 Integration into Bitcoin Core}\label{sec:impl}
We integrate HAWK-512 into Bitcoin Core\footnote{\url{https://github.com/bitcoin/bitcoin}} (development version 30.99), modifying only the full-node binary (\texttt{bitcoind}).
Our source code is publicly available.\footnote{\url{https://github.com/Spolinator/bitcoin-hawk-benchmark}}

\subsection{P2QPKH Design}
Since ECDSA's key infrastructure is deeply embedded throughout Bitcoin Core and cannot be swapped in place, we follow the precedent of Taproot, which introduced Schnorr signatures as a new witness version.
We introduce a new witness output type, Pay-to-Quantum-Public-Key-Hash (P2QPKH), functionally analogous to P2WPKH but using a HAWK-512 keypair and witness version 2:
\begin{equation}
\begin{gathered}
\texttt{ScriptPubKey (P2QPKH):}\\
\texttt{OP\_2}\ \ \texttt{OP\_PUSHBYTES\_20}\ \ \texttt{<HASH160(PubKey)>}
\end{gathered}
\end{equation}
To spend a P2QPKH output, the spender supplies the 1024-byte HAWK-512 public key and a valid signature in the witness, with an empty ScriptSig, mirroring P2WPKH's structure.
The interpreter checks that the key hashes to the witness program and verifies the signature over a BIP~143-style signature hash.
For witness version 2 only, our prototype raises the witness stack item size limit from 520 to 1025 bytes, which admits HAWK-512's 1024-byte public key. A limit of 1024 bytes would suffice.

\subsection{Implementation and Validation}
Rather than modifying Bitcoin Core's wallet, a much larger undertaking, we implement a lightweight external wallet tool (Node.js/C++) that constructs raw P2QPKH transactions for signing and broadcast via the standard \texttt{bitcoin-cli} RPC interface.
We validate the implementation on a local \emph{regtest} network by executing the full lifecycle of a P2QPKH transaction: generating a HAWK-512 keypair and deriving its address, receiving funds into a P2QPKH output from a P2WPKH wallet, and spending that output back with a HAWK-512 signature.
Both transactions are accepted and mined by the modified node without error, and decoding the resulting output confirms that the new type is recognised as \texttt{witness\_v2\_quantum\_keyhash}.

This shows that a post-quantum output type can coexist with existing output types on modified nodes.
Our changes add a separate code path for witness version 2 and are not intended to alter the rules for witness versions 0 and 1; we did not run Bitcoin Core's full test suite on the fork to confirm this.
P2QPKH has the form of a soft fork, because unmodified nodes treat witness version 2 outputs as anyone-can-spend~\cite{lombrozo2015bip141}.
P2QPKH keeps P2WPKH's 20-byte HASH160 commitment for structural parity.
A deployment should reassess this length against quantum search; for comparison, BIP~360 uses 32-byte programs with 128-bit collision resistance~\cite{beast2024bip360}.
BIP~360 now also assigns witness version 2, so a deployable design would need another witness version or integration as a P2MR leaf.

\section{Benchmarking Methodology}\label{sec:methodology}
To measure HAWK-512's impact at the network level, we benchmark on a globally distributed private Bitcoin network of physically deployed nodes on AWS, following the general approach used for Tendermint~\cite{tendermint9603510} rather than a simulator such as NS3~\cite{kim2024postquantum}.
This requires addressing four challenges: network topology, mining, workload generation, and deployment and log collection at scale.
The goal is not perfect realism but a sufficiently representative configuration.

\subsection{Network Topology}\label{sec:topology}
Essaid et al.~\cite{essaid2023characterizing} measured the reachable Bitcoin network from 2018 to 2022 and found it denser, more clustered and more assortative than random graphs, with a stable set of well-connected heavy nodes.
We generate topologies with a tiered variant of the Bianconi--Barabási fitness model~\cite{bianconi_2001}, in which a new node attaches to an existing node \(i\) with probability \(\Pi_i = \eta_i k_i / \sum_j \eta_j k_j\), where \(\eta_i\) is the fitness and \(k_i\) the degree of node \(i\).
Nodes belong to four tiers by peer count (light, medium, heavy and super-heavy), each with its own fitness \(\eta\), within Bitcoin Core's default limits of 125 connections and 8 full-relay outbound connections.
Heavier nodes join first and backfill their outbound quota at the end, and nodes connect only to peers that have already joined, mimicking real network growth.
Nodes are mapped onto AWS regions using empirical geolocation data of discoverable Bitcoin nodes\footnote{\url{https://bitnodes.io}} (1 Jan--31 Mar 2026), with unavailable regions redistributed to their nearest available neighbour.
A geo-bias term \(q\) favours geographically closer peers, weighted against fitness:
\begin{equation}
\begin{gathered}
g_i(d_i) = \frac{1}{1+d_i/s},\qquad f_i = \eta_i(k_i+1),\\
\Pi_i = (1-q)\,\frac{f_i}{\sum_j f_j} + q\,\frac{g_i}{\sum_j g_j},
\end{gathered}
\end{equation}
where \(k_i\) is now the in-degree of candidate \(i\), incremented by one so that nodes without inbound peers can still be chosen, \(d_i\) the distance between the regions of the joining node and candidate \(i\), \(s\) a scale parameter, and the sums run over earlier nodes with free connection slots.
Super-heavy nodes use a reduced bias of \(0.75q\), since they represent globally connected infrastructure.
The deployed graph has 1000 nodes in 26 regions, 473 of them in Europe; it contains 30 super-heavy, 140 heavy, 730 medium and 100 light nodes and 7617 directed edges.
The deployed graph is more clustered than a random graph of the same density (average clustering 0.084 against about 0.015), but it is disassortative (degree assortativity \(-0.17\)), unlike the live network that Essaid et al.\ describe.
Generating a representative topology constitutes a distinct research challenge, as only reachable nodes are discoverable and the connections within the live network are not publicly observable. Consequently, these connections must be inferred using dedicated measurement techniques~\cite{neudecker2016timing,delgado2019txprobe}.
We therefore regard the topology as empirically motivated in its tier structure and geography, not as validated.

\subsection{Mining}\label{sec:mining}
Rather than running real proof-of-work, we model block arrivals as a Poisson process with a ten-minute mean~\cite{nakamoto2009bitcoin}, an approximation from which real arrivals deviate as difficulty and hashrate change~\cite{bowden2020modeling}.
We restrict mining to the 170 heavy and super-heavy nodes, a modelling assumption that reflects the concentration of mining in well-connected infrastructure.
Each of these \(h=170\) nodes runs a background script that samples a waiting time from an exponential distribution with rate \(\lambda_{\mathrm{net}}/h\), where \(\lambda_{\mathrm{net}}\) is the target rate of one block per 600~s.
The script calls \texttt{generatetoaddress} once the waiting time elapses and resets on receipt of a competing block via bitcoind's ZeroMQ interface.

\subsection{Workload Generation}\label{sec:workload}
A C++ \emph{transaction generator} splits coinbase outputs into thousands of source UTXOs and spends each in a single-input, two-output transaction signed with the scheme under test.
It submits transactions via direct RPC to nodes sampled according to an empirically motivated distribution (60\% super-heavy, 30\% heavy, 10\% medium), reflecting how real transactions enter the network through exchanges, mining pools and hobbyist nodes.
Benchmark-only changes, separate from P2QPKH, set coinbase maturity to zero on regtest (a consensus relaxation), raise the mempool cluster, ancestor and descendant limits, and permit duplicate-address outputs in the \texttt{createrawtransaction} RPC.

\subsection{Deployment and Measurement}\label{sec:deployment}
Infrastructure is provisioned with OpenTofu across a phased single-region (15 nodes) then multi-region (1000 nodes, 26 AWS regions) rollout.
Multi-region deployment requires an AWS Cloud WAN core network connecting per-region VPCs and Cross-Region Replication for shared artefact and log storage.
Since CloudWatch-based log ingestion does not scale economically to 1000 nodes, a Fluent Bit agent on every node enriches, parses and filters Bitcoin Core's logs, removes duplicate gossip events with a Bloom filter, and forwards structured JSON via Amazon Data Firehose to Parquet-formatted S3 storage, queryable through AWS Glue and Athena.
This reduces ingested log volume roughly tenfold relative to a naive CloudWatch approach (from about 30~GB to 3~GB for a 1000-node, five-hour run) while preserving the fields needed to compute propagation times, mempool occupancy and connection latency.
We take a node's block reception time from Bitcoin Core's \texttt{NewPoWValidBlock} event, which fires once a block has been received or reconstructed and its header and structure have been checked.
Block connection time is the interval from that event to the \texttt{BlockChecked} event, which follows UTXO and script validation.
Nodes run Bitcoin Core's default relay configuration, so BIP~152 compact-block relay is active~\cite{corallo2016bip152}.
High-bandwidth peers then forward a block at \texttt{NewPoWValidBlock}, before full validation.
A compact block carries a 6-byte short identifier per transaction, and the receiver fetches missing transactions separately.
Bitcoin Core also caches script-validation results at mempool acceptance and reuses them during block connection, so connection time largely excludes signature verification for transactions a node already holds.

\section{Evaluation}\label{sec:eval}

\subsection{Runs and Data}\label{sec:bm-setup}
We ran one benchmark per scheme on the same \(N=1000\)-node topology (geo-bias \(q=0.6\), scale \(s=3000\)~km, controller in \texttt{eu-west-2}).
The HAWK-512/P2QPKH run (HAWK) took place on 22 April 2026 and the ECDSA/P2WPKH run (Vanilla) on 9 May 2026, both with the same one-input, two-output transaction structure.
Each run lasted until 30 blocks were mined, under a constant rate of 5 transactions per second (TPS) for HAWK and 14~TPS for Vanilla.
The HAWK rate kept the mempool saturated, but the Vanilla rate was set too low.
The Vanilla mempool repeatedly drained and many Vanilla blocks were not full, so we compare equally filled blocks where relevant.
During the Vanilla run, the \texttt{eu-west-2} nodes failed to deploy correctly and were restarted about an hour after the start.
Our propagation analyses therefore exclude that hour and use the remaining 23 Vanilla blocks, whereas block statistics, connection times and throughput use all 30.
Propagation analyses further exclude blocks that took more than 10~s to reach 50\% of the nodes.
This retains all 30 HAWK blocks but only 18 of the 23 Vanilla blocks.
Because this filter depends on the outcome, it removed 5 of the 13 full Vanilla blocks after the restart and no block that was not full.
The five excluded blocks held 7105 to 7116 transactions and took about 15 to 200~s to reach half of the nodes.
Three of them were the first three blocks after the excluded hour, but our logs cannot determine the cause of the delay.
No retained block took more than about 5~s to reach half of the nodes, so the results do not depend on the exact threshold.
Adoption percentages refer to the nodes that logged a block; over all 30 blocks of each run, these averaged 971 per HAWK block and 928 per Vanilla block.

\begin{figure}[t]
    \centering
    \includegraphics[width=\linewidth,trim=0 0 464 25,clip]{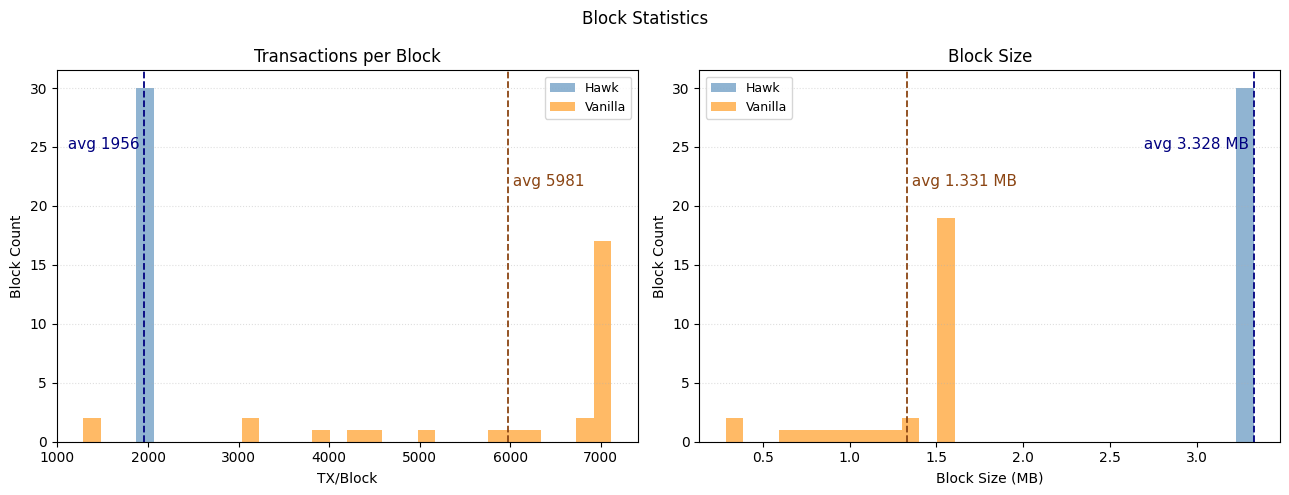}
    \caption{Transactions per block for HAWK-512 and Vanilla (30 blocks each). All HAWK blocks are full; many Vanilla blocks are not.}\label{fig:block-statistics}
\end{figure}

\begin{figure}[t]
    \centering
    \includegraphics[width=\linewidth,trim=0 0 431 49,clip]{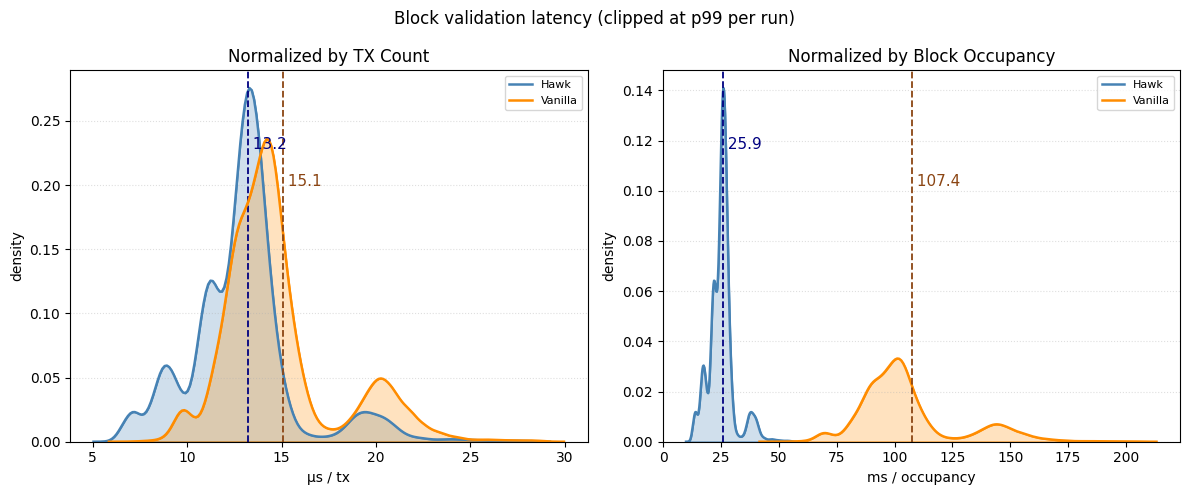}
    \caption{Block connection time per transaction over all (block, node) pairs, with the display clipped at the 99th percentile per run. Dashed lines mark the means.}\label{fig:validation}
\end{figure}

\begin{figure*}[t]
    \centering
    \includegraphics[width=\textwidth]{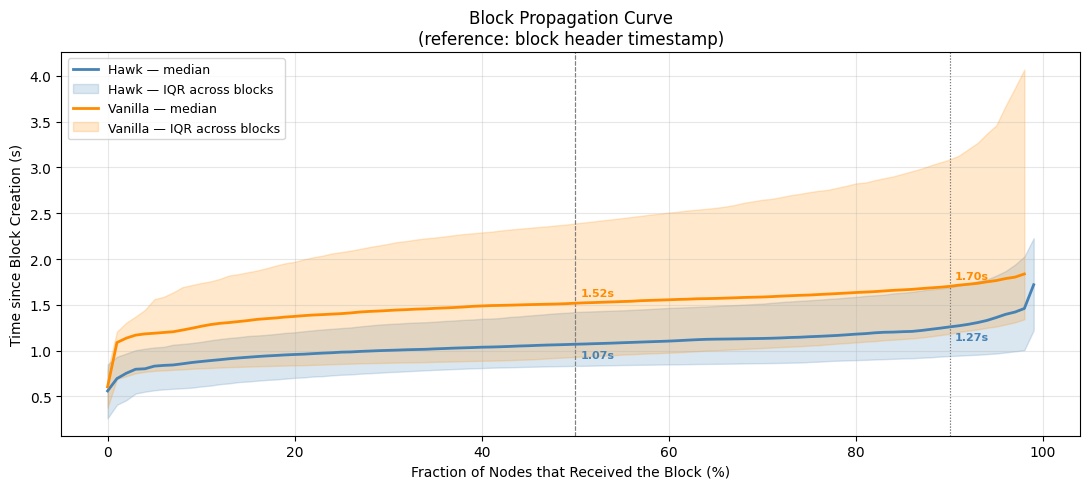}
    \caption{Block propagation curves for HAWK-512 (30 blocks) and Vanilla (18 of 23 blocks after filtering), measured from the block-header timestamp without controlling for block origin. Lines show medians and bands the interquartile range across blocks.}\label{fig:block-propagation}
\end{figure*}

\begin{figure*}[t]
    \centering
    \includegraphics[width=\textwidth]{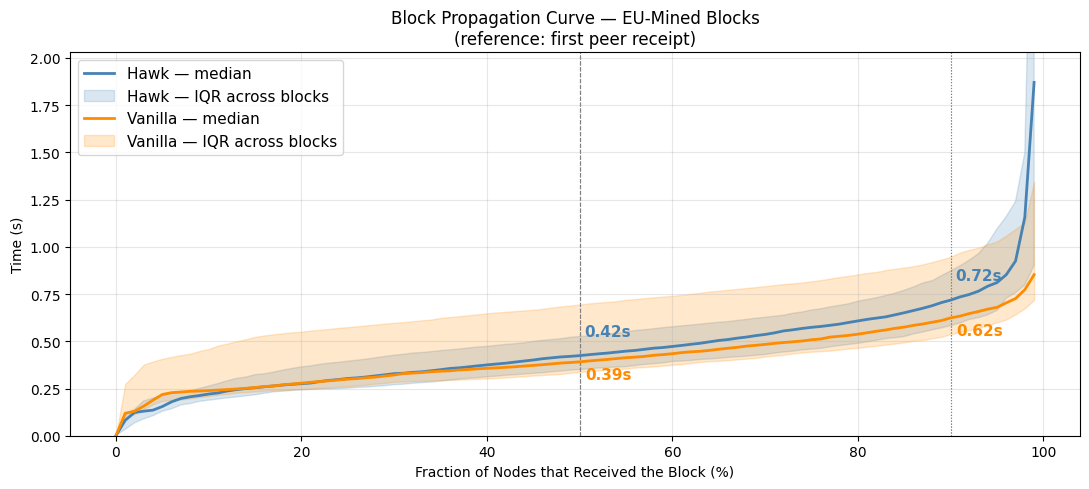}
    \caption{Block propagation curves for HAWK-512 and Vanilla, restricted to Europe-mined blocks (8 per scheme after filtering) and measured from the earliest reception time of each block across all nodes. Lines show medians and bands the interquartile range across blocks.}\label{fig:propagation-europe}
\end{figure*}

\begin{table}[t]
\centering
\caption{Measured results for one run per scheme, with model predictions where available.}\label{tab:results}
\small
\setlength{\tabcolsep}{3.5pt}
\begin{tabular}{@{}lrrrr@{}}
\toprule
Quantity & HAWK & Vanilla & Ratio & Model \\ \midrule
TX/block, mean                  & 1956  & 5981  & 0.327 & --- \\
TX/block, fullest block         & 1956  & 7116  & 0.275 & 0.286 \\
Block size (MB), mean           & 3.328 & 1.331 & 2.50  & --- \\
Block size (MB), full blocks    & 3.328 & 1.582 & 2.10  & 2.15 \\
Connection time (\(\mu\)s/TX)   & 13.2  & 15.1  & 0.876 & --- \\
Connection time (ms/full block)\(^\dagger\) & 25.9  & 107.4 & 0.241 & --- \\
Throughput (TPS)                & 3.97  & 12.75 & 0.31  & --- \\
Capacity at 600-s blocks (TPS)\(^\dagger\) & 3.26 & 11.86 & 0.275 & 0.286 \\
Time to 50\%, Europe (s)        & 0.42  & 0.39  & 1.08  & --- \\
Time to 90\%, Europe (s)        & 0.72  & 0.62  & 1.16  & --- \\
\bottomrule
\end{tabular}\par
\vspace{4pt}
\parbox{\columnwidth}{\footnotesize Ratios are HAWK over Vanilla. Full Vanilla blocks are the 17 blocks with 7105 to 7116 transactions. \(^\dagger\)Derived values. Full-block connection time multiplies the per-transaction time by each run's maximum TX/block, and capacity divides the benchmark transactions of a full block (1955 and 7115) by 600~s. Propagation times are medians across Europe-mined blocks (8 per scheme), measured from the earliest reception time of each block.}
\end{table}

\subsection{Block Capacity}\label{sec:static}
All 30 HAWK blocks were full, with 1956 transactions and 3.328~MB each (Figure~\ref{fig:block-statistics}).
Vanilla blocks averaged 5981 transactions, 16\% fewer than the fullest Vanilla block (7116), because the injected transaction rate was insufficient to keep the mempool saturated throughout the run.
Average transactions per block (TX/block) therefore fall to \(0.327\times\), or to \(0.275\times\) against the fullest Vanilla block, which is 4\% below the predicted \(0.286\times\) (Table~\ref{tab:results}).
Average block size rises to \(2.50\times\), or to \(2.10\times\) for full blocks, 2\% below the predicted \(2.15\times\).
The full-block values follow exactly from the transaction weights under Bitcoin Core's block template limit (Section~\ref{sec:alg-benchmark}), which confirms that the prototype weighs P2QPKH witness data as intended.
The remaining deviations from the closed form come from its approximate byte accounting.

\begin{finding}
Full-block capacity follows Bitcoin's weight accounting: a P2QPKH transaction weighs 3.64 times as much as a P2WPKH transaction, so full HAWK-512 blocks hold \(0.275\times\) as many transactions and are \(2.10\times\) as large.
\end{finding}

\begin{figure*}[t]
    \centering
    \includegraphics[width=\textwidth]{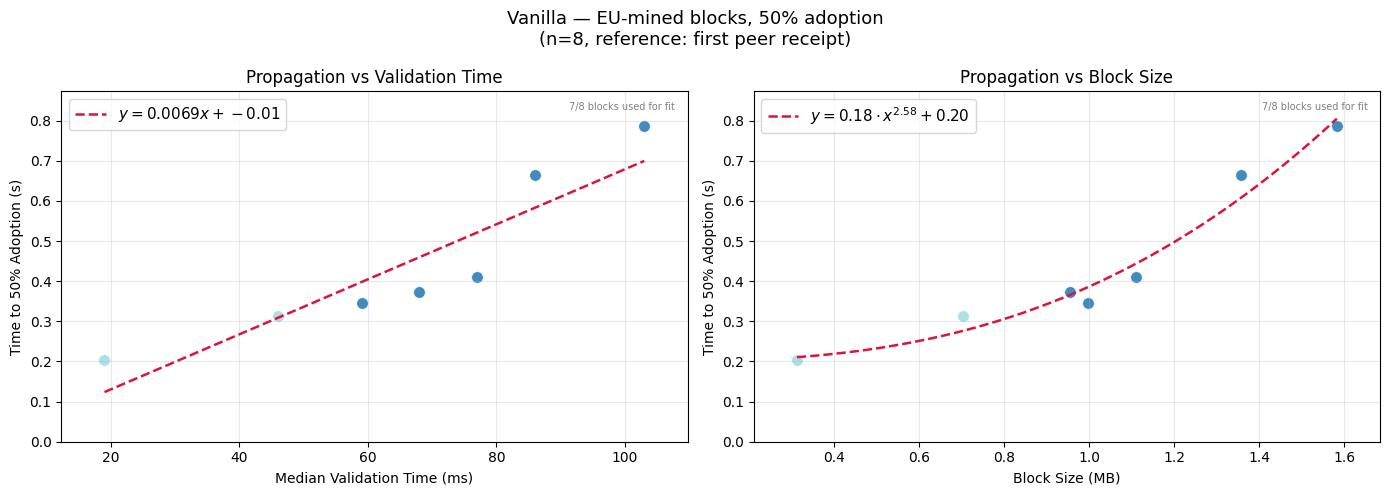}
    \caption{Time to 50\% adoption versus median block connection time (labelled validation time) and block size for Europe-mined Vanilla blocks. One of the 8 blocks, a full block that reached half of the nodes in 3.5~s, was excluded from both fits by an interquartile-range rule and is not shown. Marker colour indicates the mining region.}\label{fig:regression}
\end{figure*}

\subsection{Block Connection Time}\label{sec:validation}
Block connection took on average 13.2~\(\mu\)s per transaction for HAWK and 15.1~\(\mu\)s for Vanilla, a ratio of 0.876, i.e.\ 12\% less time per transaction for HAWK (Figure~\ref{fig:validation}).
Normalised to a full block, it took 25.9~ms versus 107.4~ms, a ratio of 0.241, so equally filled HAWK blocks connect \(4.15\times\) faster.
This normalisation scales the per-transaction time by each run's maximum TX/block, so the ratio equals, by construction, the product of the TX/block ratio of 0.275 and the per-transaction ratio of 0.876.
The isolated benchmark shows nearly identical verification times for HAWK-512 and ECDSA (Table~\ref{tab:sigsize}).
Because block connection reuses script results cached at mempool acceptance (Section~\ref{sec:deployment}), we do not attribute the per-transaction difference to signature verification.
It may also reflect differences between the two runs, and per-transaction averages include fixed per-block costs, which weigh more in the underfilled Vanilla blocks.
For transactions that a node accepted to its mempool before the block arrived, Bitcoin Core therefore verifies signatures during transaction relay rather than during block connection.
Initial block download and blocks with unseen transactions still verify signatures at connection, a case we did not measure.

\subsection{Throughput}\label{sec:dynamic}
Average network throughput, measured as mined benchmark transactions per second over the transaction-injection window, is 3.97~TPS (HAWK) versus 12.75~TPS (Vanilla), a \(0.31\times\) factor.
It combines the \(0.327\times\) TX/block ratio with a \(0.95\times\) ratio of block rates, since the realised mean block intervals were 468~s for HAWK and 443~s for Vanilla, both below the 600-s target over only 30 blocks. Under exponential block intervals, a 30-block mean at or below 468~s or 443~s has a probability of about 11\% and 6\%, respectively. We found no error in the miners' timer reset, but cannot exclude another cause.
With the ten-minute target, a full block's 1955 HAWK or 7115 Vanilla benchmark transactions correspond to a capacity of 3.26 or 11.86~TPS (\(0.275\times\)).
Since the Vanilla run was demand-limited, this capacity ratio, not the observed throughput ratio, measures the cost of HAWK-512.

\subsection{Block Propagation}\label{sec:model}
Block propagation curves rise steeply over the first few percent of nodes and then increase gradually (Figure~\ref{fig:block-propagation}).
Measured from the block-header timestamp, HAWK blocks reached half of the nodes in a median 1.07~s versus 1.52~s for Vanilla.
This comparison is confounded.
Header timestamps have one-second resolution and include block assembly at the miner.
Block origin also differs between runs. Europe hosts the largest concentration of nodes (473 of 1000), and 11 of the 23 analysed Vanilla blocks (8 of the 18 in Figure~\ref{fig:block-propagation}) were mined there against 8 of the 30 HAWK blocks, so the two runs are not comparable without controlling for origin. Europe is also the only region supplying enough same-origin blocks in both runs to compare at all.

We therefore restrict the comparison to Europe-mined blocks and measure propagation from the earliest reception time of each block across all nodes, which removes block assembly (Figure~\ref{fig:propagation-europe}).
This keeps all 8 Europe-mined HAWK blocks and 8 of the 11 Europe-mined Vanilla blocks; the 10-s filter removed the other three, which were full.
HAWK blocks reached 50\% of the nodes in a median 0.42~s versus 0.39~s for Vanilla (\(1.08\times\)), and 90\% in 0.72~s versus 0.62~s (\(1.16\times\)).
The interquartile ranges across blocks overlap substantially, although beyond about 95\% of the nodes the HAWK median curve rises more steeply than the Vanilla curve.
The comparison is also not fill-matched: all HAWK blocks were full at 3.33~MB, whereas seven of the eight Vanilla blocks, those shown in Figure~\ref{fig:regression}, range from 0.31 to 1.58~MB and only one of them is full. The eighth Vanilla block, left out of the fits as an outlier, is also full. In total, 5 of the 11 Europe-mined Vanilla blocks were full. The 2 retained full blocks reached half of the nodes in 0.79~s and 3.5~s, and the 3 that the filter removed took 15 to 199~s, so all 5 were slower than the HAWK median of 0.42~s. Without the outcome filter, the median time to reach half of the nodes is 0.66~s over all 11 Europe-mined Vanilla blocks and 15~s over the 5 full ones.
Mempool state also differed: the HAWK mempool held a growing backlog, whereas the Vanilla mempool drained before most blocks.
With eight blocks per scheme from one run per scheme, we cannot establish the sign of the difference.
HAWK's full blocks did not propagate markedly more slowly than the retained Vanilla blocks, most of which were smaller in bytes but held more transactions.
Compared by transaction count, however, the two Vanilla blocks in Figure~\ref{fig:regression} closest to HAWK's 1956 transactions (1409 and 3166) reached half of the nodes faster, in about 0.2~s and 0.3~s.
The data therefore cannot separate a cost that scales with block bytes from one that scales with the number of transactions, as compact-block announcements and block connection time do.

We also evaluated a simple propagation heuristic.
For seven of the eight Europe-mined Vanilla blocks, time to 50\% adoption fits \(0.0069v-0.01\)~s in median block connection time \(v\) (ms) and \(0.18B^{2.58}+0.20\)~s in block size \(B\) (MB) (Figure~\ref{fig:regression}).
The heuristic multiplies the block-connection-time ratio \(r_{v_B}=\gamma/r_W\), where \(\gamma=0.876\) is the per-transaction connection-time ratio, by the size term \(r_B^{2.58}\).
This gives \(r_{s,50} = r_{v_B}\,r_B^{2.58}\), which equals 1 for ECDSA.
For HAWK-512 (\(\alpha=15.038\)) it predicts \(r_{s,50}\approx 1.797\), whereas we measured \(1.08\), so it overpredicts the excess delay about tenfold.
We do not consider this heuristic supported.
In these blocks, connection time and size both scale with the number of transactions, so the two fits cannot separate their effects, and multiplying them counts the common driver twice.
The ratio form also drops the fitted intercepts.
The exponent 2.58 is fitted on seven blocks, and the exponent of 2.56 that the same blocks give at 90\% adoption is not independent evidence.
HAWK blocks lie outside the fitted size range, where the size fit alone predicts 4.2~s instead of the observed 0.42~s.
Finally, compact-block relay forwards blocks before full validation, so connection time need not accumulate at every hop.
A propagation model for post-quantum schemes needs controlled block sizes, several schemes and repeated runs.

\begin{finding}
Controlling for block origin, full HAWK-512 blocks reached half of the nodes about as fast as the mostly smaller Vanilla blocks, but eight blocks per scheme, an outcome-based filter and unmatched fill leave the sign and size of any penalty open.
\end{finding}

\subsection{Threats to Validity}\label{sec:threats}
Each scheme ran once, on different days, so run-level conditions are confounded with the scheme.
Blocks, not node observations, are the unit of analysis, which leaves 30, 18, 8 or 7 blocks per comparison.
The Vanilla run additionally had a deployment failure, a transaction rate set too low and five full blocks with unexplained slow propagation that our filter excluded.
Nodes ran in AWS data centres with regtest chain parameters, which differ from residential links and mainnet conditions.
The isolated benchmark used liboqs or reference implementations and an OpenSSL P-256 baseline rather than Bitcoin Core's secp256k1 library, so its verification times are indicative only.
We did not measure bandwidth, mempool memory or initial block download, and we leave the transaction-propagation data in our logs for future analysis.
A P2QPKH benchmark transaction serialises to about 1700 bytes against 222 bytes for P2WPKH, so per-transaction relay and storage costs grow about 7.7-fold, whereas full blocks grow 2.1-fold.

\section{Conclusion and Future Work}\label{sec:conclusion}
We show that a post-quantum signature scheme can be added to Bitcoin Core as a new witness output type that coexists with the existing output types, and we measure its network-level cost on a 1000-node globally distributed private network.
For HAWK-512, the largest cost we identified is block capacity: full blocks hold \(0.275\times\) as many transactions and are \(2.10\times\) as large, as Bitcoin's weight accounting predicts.
Block connection becomes cheaper per block because fewer transactions fit.
HAWK's withdrawal does not affect the capacity model, which depends on a scheme only through its key and signature sizes, but our connection-time and propagation results describe only the HAWK-512 implementation we measured.

Two directions matter most going forward.
\emph{Network migration}: deploying such a type on the live network would require a soft fork with an activation mechanism, and all funds held in quantum-vulnerable addresses would still need to be moved to post-quantum outputs.
HAWK's withdrawal also shows that an output type bound to a single algorithm may itself require a further migration, which favours crypto-agile designs.
\emph{Targeted benchmarking}: a more deterministic setup that fixes block times and miner locations would remove two confounding factors identified here, the random block intervals and the dependence of propagation on block origin.
Saturated runs for both schemes, fill-matched blocks, repeated runs per scheme and logging of compact-block reconstruction would reduce the remaining uncertainty and could explain the slow full Vanilla blocks.
Extending the platform to Falcon (FN-DSA) and ML-DSA would supply the independent data points needed to test whether any propagation model holds across schemes.

\section*{Acknowledgment}
The authors used Claude (Anthropic) to draft and edit text in the abstract and Sections~\ref{sec:intro}--\ref{sec:conclusion}, check notation and compare reported numbers and references with their sources.
For the implementation, benchmarks and analysis in Sections~\ref{sec:impl}--\ref{sec:eval}, the authors also used Claude to write scripts, debug code, resolve integration issues and process and visualise experimental data.
The authors used OpenAI Codex to prepare the review and preprint versions of the \LaTeX{} source, edit this disclosure and check the review PDF.
The authors reviewed, verified and edited all AI-assisted text and code, and take full responsibility for the content of this paper.

\bibliographystyle{IEEEtran}
\bibliography{references}

\end{document}